\documentclass[lettersize,journal]{IEEEtran}
\usepackage{amsmath,amsfonts}
\usepackage{amssymb}
\usepackage{algorithmic}
\usepackage{algorithm}
\usepackage{array}
\usepackage[caption=false,font=normalsize,labelfont=sf,textfont=sf]{subfig}
\usepackage{textcomp}
\usepackage{stfloats}
\usepackage{url}
\usepackage{verbatim}
\usepackage{graphicx}
\usepackage{cite}

\usepackage[colorlinks, linkcolor=black, citecolor=black, urlcolor=black]{hyperref}
\usepackage{booktabs}
\usepackage{xcolor}
\usepackage{soul}
\definecolor{myYellow}{HTML}{FFF8C5}
\definecolor{myGray}{HTML}{F2F2F2}
\sethlcolor{myYellow}
\usepackage{multirow}

\begin{document}

\title{ResiliTFHE: A Resilient Framework for Torus Fully Homomorphic Encryption Evaluation on CPUs}

\author{Ge~Yu,
        Jianan~Mu,
        Liang~Kong,
        Tenghui~Hua,
        Jing~Ye,
        and Huawei~Li%
\thanks{Ge Yu is with the School of Advanced Interdisciplinary Sciences,
University of Chinese Academy of Sciences, Beijing, China
(e-mail: yuge23s@ict.ac.cn).}%
\thanks{Jianan Mu, Tenghui Hua, Jing Ye, and Huawei Li are with the
Institute of Computing Technology, Chinese Academy of Sciences,
Beijing, China
(e-mail: mujianan@ict.ac.cn; huatenghui24s@ict.ac.cn; yejing@ict.ac.cn; lihuawei@ict.ac.cn).}%
\thanks{Liang Kong is with Tsinghua University, Beijing, China
(e-mail: kongrenky@163.com).}%
\thanks{Corresponding author: Jianan~Mu and Huawei~Li.}%
\thanks{This work has been submitted to the IEEE for possible
publication. Copyright may be transferred without notice,
after which this version may no longer be accessible.}
}



\maketitle

\begin{abstract}
As cloud outsourcing becomes increasingly prevalent, Torus Fully Homomorphic Encryption (TFHE) has become an important fully homomorphic encryption (FHE) scheme for protecting the privacy of sensitive data during outsourced computation. By leveraging programmable bootstrapping (PBS) to directly evaluate lookup tables over encrypted data, TFHE supports precise logic and nonlinear computation. However, compared with plaintext computation, its substantially higher computational cost exposes ciphertext evaluation to a greater risk of transient hardware faults. 
Despite increasing attention to FHE robustness, TFHE-specific reliability issues remain largely unexplored.
In this paper, we propose \textbf{ResiliTFHE}, a resilient framework for TFHE evaluation on CPUs. 
First, we conduct a systematic fault-injection study to characterize how transient faults affect and propagate through TFHE evaluation. 
Based on these insights, ResiliTFHE provides comprehensive operator-level protection for TFHE: performance-critical operators, including NTT, VCMM, KeySwitch and Decompose, are protected using operator-specific algorithm-based fault tolerance (ABFT) or algebraic reconstruction, while the remaining lightweight operations are covered by dual modular redundancy (DMR). 
Exploiting the observed fault-propagation behavior, ResiliTFHE further introduces a sensitivity-aware application-level deployment mechanism, allowing users to selectively protect PBS nodes and balance reliability against protection overhead. 
Experimental results show that ResiliTFHE maintains near fault-free accuracy under increasing fault rates, achieves an 8.08$\times$ average reduction in protection overhead compared with DMR, and limits full-protection end-to-end overhead to 10.6\%--11.5\%.

\end{abstract}

\begin{IEEEkeywords}
Fully Homomorphic Encryption, Reliability, Algorithm-Based Fault Tolerance, CPU
\end{IEEEkeywords}
\section{Introduction}
\label{sec:intro}
\begin{figure}[t]
    \centering
    \includegraphics[width=\linewidth]{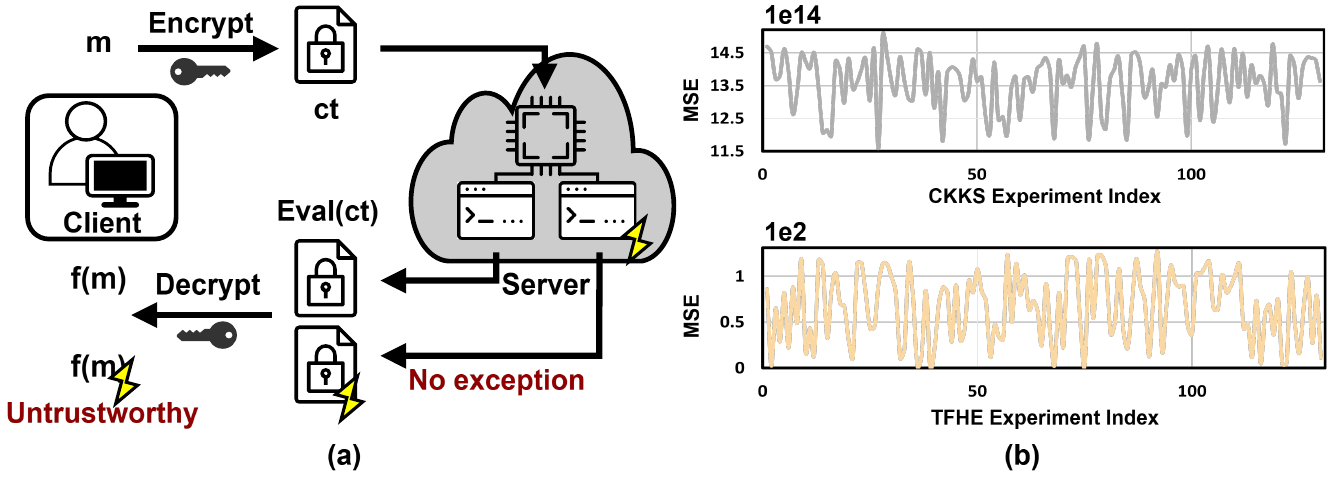}
    \caption{(a) FHE workflow under hardware faults. (b) MSE between expected and fault-injected decrypted results under single-bit faults for CKKS and TFHE.
    }
    \label{fig:workflow_sdc}
\end{figure}

As cloud outsourcing becomes increasingly prevalent, protecting the privacy of sensitive data during outsourced computation has become a critical concern. Fully Homomorphic Encryption (FHE)~\cite{FHE} addresses this challenge by enabling computation directly over ciphertexts. As illustrated in Fig.~\ref{fig:workflow_sdc}(a), the client encrypts plaintext data and sends only ciphertexts to the server, which performs the requested computation without learning the underlying inputs. Among major FHE schemes, BFV~\cite{BFV} and CKKS~\cite{CKKS} are well suited for SIMD-style arithmetic computation, but evaluating non-linear functions in these schemes typically relies on polynomial approximation, which introduces approximation error. In contrast, TFHE~\cite{TFHE} supports direct lookup-table-based function evaluation through Programmable Bootstrapping (PBS)~\cite{PBS}, without such approximation loss, making it particularly attractive for precision-sensitive outsourced applications such as secure payments~\cite{FHEVM}, Private Information Retrieval (PIR)~\cite{PIR} and Privacy-Preserving Data Analysis (PPDA)~\cite{PPDA}. In this paper, we focus on TFHE.

Despite its strong privacy benefits for cloud outsourcing, FHE-based outsourced computation faces serious reliability risks in the presence of hardware faults. \textbf{First, hardware faults are more likely to affect FHE execution:} Since FHE evaluation is typically four to five orders of magnitude slower than plaintext computation~\cite{F1}, its substantially prolonged execution time leaves the workload exposed to a much higher probability of hardware-induced errors in modern servers~\cite{google_sdc,meta_sdc}. \textbf{Second, data corruption may remain unrecognized by the server:} Unlike plaintext execution, where faults often manifest as observable abnormal values or runtime exceptions, a cloud server evaluates FHE entirely over semantically opaque ciphertexts. Consequently, as illustrated in Fig.~\ref{fig:workflow_sdc}(a), the server can continue the evaluation without detecting that an intermediate state has already been corrupted by hardware faults, eventually producing a faulty output ciphertext. \textbf{As a result, silent corruptions render decrypted results untrustworthy:} Upon decryption, the final output may already have been corrupted by hardware faults, undermining confidence in its correctness. Relying on such fault-corrupted outputs for critical decisions could lead to severe consequences in sensitive domains such as finance or healthcare.

Recent studies have begun to examine the reliability of FHE under hardware faults during outsourced computation. For example, GlitchFHE~\cite{glitchfhe} shows that a single bit-flip injected into the bootstrapping stage of CKKS can cause the Mean Squared Error (MSE) between expected and corrupted outputs to rise to $10^{14}$, resulting in a conspicuously abnormal numerical output. In contrast, our study reveals qualitatively different fault effects in TFHE. As illustrated in Fig.~\ref{fig:workflow_sdc}(b), when a single-bit fault is injected during the evaluation of TFHE, the decrypted output can remain within the discrete plaintext space $\mathbb{Z}_p$ while still becoming incorrect, leading to a much smaller MSE (around $10^2$) compared to the magnitude $10^{14}$ observed in CKKS. In other words, unlike the conspicuous numerical explosion observed in CKKS, faults in TFHE manifest as plausible-looking yet erroneous outputs. This makes fault-induced corruptions in TFHE substantially more stealthy and harder to expose from the final result alone. These observations suggest that TFHE faces a distinct Silent Data Corruption (SDC) challenge that is not well captured by prior fault studies on arithmetic-oriented FHE schemes.

Despite the stealthy fault manifestations described above, a systematic protection methodology for reliable TFHE evaluation has yet to be established, due to several challenges ranging from underlying fault effects to system-level integration. \textbf{First, TFHE-specific fault effects are not yet sufficiently understood:} existing fault studies have focused mainly on arithmetic FHE schemes such as CKKS and BFV, whose fault effects and propagation behaviors, as discussed in Fig.~\ref{fig:workflow_sdc}(b), differ substantially from those of TFHE. Since protection methods are tailored to the underlying fault behavior, these prior observations cannot be directly transferred to TFHE. \textbf{Second, reliable TFHE evaluation requires a comprehensive, low-overhead protection scheme:} prior efforts mainly protect isolated components, most notably the NTT, making such approaches difficult to extend into a complete protection solution for TFHE evaluation. \textbf{Third, the deployment of the protection scheme lacks an application-level trade-off between reliability and overhead:} while comprehensive end-to-end protection ensures high reliability, it often introduces substantial performance overhead. In practice, user requirements vary: some applications prioritize execution speed and can accept a slightly relaxed reliability bound to achieve higher efficiency.

To address the above challenges, we provide a comprehensive study and present ResiliTFHE, a resilient framework for TFHE evaluation on CPUs. 
First, we conduct large-scale fault-injection experiments to analyze fault effects and propagation behaviors in TFHE evaluation. 
Next, we develop a comprehensive operator-level protection scheme that covers both performance-critical operators and the remaining lightweight operations. 
To make this protection practical on CPUs, we further tailor ABFT-based error detection to the computational and data-access characteristics of TFHE operators, thereby reducing the performance bottlenecks of naive ABFT. 
Finally, we analyze the fault sensitivity of PBS nodes and propose a sensitivity-aware deployment mechanism, allowing flexible trade-offs between reliability and performance for different user requirements. Our main contributions are as follows:


\begin{itemize}
    \item \textbf{Systematic fault study.} We conduct large-scale fault injection experiments to characterize the effects and propagation behavior of transient faults in TFHE evaluation, showing that even a single bit-flip can lead to silently erroneous decrypted outputs.

    \item \textbf{Protection framework.} We propose \textbf{ResiliTFHE}, a resilient framework for TFHE evaluation on CPUs, designed to significantly improve execution reliability.
    
    \item \textbf{Operator-level protection.} We develop a comprehensive operator-level protection scheme for TFHE and optimize ABFT overhead to make the protection more CPU-friendly.

    
    \item \textbf{Application-level deployment.} We propose an application-level deployment mechanism that exploits the low fault sensitivity of certain PBS nodes, enabling users to selectively deploy protection according to their reliability requirements, and thereby reduce the overhead.

    
    \item \textbf{Implementation and evaluation.} 
    We implement the proposed framework in OpenFHE and evaluate it on representative TFHE applications. Experimental results show that ResiliTFHE maintains near fault-free accuracy under increasing fault rates, achieves an 8.08$\times$ average reduction in protection overhead compared with DMR, and limits full-protection end-to-end overhead to 10.6\%--11.5\%.
    
\end{itemize}

\section{Preliminaries} 
\subsection{TFHE and Homomorphic Boolean circuits}
\label{subsec:core_concepts}

In this section, we briefly review the core cryptographic primitives of the TFHE scheme. The main notations and parameters used throughout this paper are summarized in Table~\ref{tab:parameters}.

{\textbf{LWE Ciphertexts:}} The fundamental data structure in TFHE is the Learning With Errors (LWE) ciphertext. Let $\mathbb{Z}_q$ denote the ring of integers modulo $q$, $m \in \mathbb{Z}_p$ be the plaintext message, and $\mathbf{s} \in \mathbb{Z}_q^n$ denote the secret key. 
An LWE ciphertext that encrypts $m$ takes the form
\begin{equation}
\label{eq:lwe_encryption}
    \text{LWE}_\mathbf{s}^{n,q}(m)=(\mathbf{a}, b) = \bigl(\mathbf{a}, \langle \mathbf{a}, \mathbf{s} \rangle + \Delta m + e \bigr) \bmod q,
\end{equation}
where $\mathbf{a} \in \mathbb{Z}_q^n$ is uniformly sampled, the noise $e$ is drawn from a discrete Gaussian distribution $\chi_\sigma$, and $\Delta$ is the scaling factor. For an LWE ciphertext $ct=(\mathbf{a}, b)$, its phase under secret key $\mathbf{s}$ is defined as
\begin{equation}
    \phi_{\mathbf{s}}(ct)= b-\langle \mathbf{a}, \mathbf{s} \rangle \equiv \Delta m + e \pmod q.
\end{equation} The phase can be viewed as the encoded plaintext perturbed by noise. Accordingly, decryption amounts to dividing the phase by $\Delta$ and rounding it to the nearest plaintext representative. Correct decryption requires the phase to remain within the decision interval of the intended plaintext representative, which is typically ensured when the noise magnitude satisfies $|e|<\frac{\Delta}{2}$.


{\textbf{Programmable Bootstrapping for Homomorphic Circuits:}} The core operation in TFHE is programmable bootstrapping (PBS), which simultaneously refreshes ciphertext noise and evaluates a look-up table (LUT) on encrypted data, thereby making this scheme functionally complete. This unique feature  distinguishes TFHE from arithmetic-oriented FHE schemes that typically rely on polynomial approximation for non-linear computation. Leveraging this capability, compilation tools, such as Google Transpiler~\cite{Transpiler}, can translate ordinary plaintext programs into functionally complete and unbounded-depth homomorphic Boolean circuits. Ultimately, this makes TFHE a highly versatile cryptographic scheme that can be easily integrated and deployed across various applications.

\subsection{Performance-Critical Operators}
\label{subsec:performance_operators}
The evaluation latency of TFHE on CPUs is primarily dominated by a small set of performance-critical operators. In particular, four core operators, namely NTT, VCMM, KeySwitch, and Decompose, collectively account for nearly 99\% of the total execution time across different parameter settings~\cite{strix,binfhe}. Therefore, these operators are the main targets of our protection design. 

\begin{itemize}
    \item \textbf{NTT:} The number theoretic transform (NTT) is used to switch polynomials between the coefficient domain and the evaluation domain, thereby enabling efficient polynomial multiplication. Since polynomial multiplications are invoked extensively in bootstrapping, NTT constitutes a major portion of the overall execution cost.
    \item \textbf{VCMM:} The vector component-wise modular multiplication (VCMM) is used to compute the external product between the decomposed input polynomial vector and the bootstrapping key in the evaluation domain. This operator forms the computational core of the external product and is one of the most time-consuming stages in PBS.
    \item \textbf{KeySwitch:} KeySwitch is used to convert an LWE ciphertext encrypted under an intermediate key space back to the original secret-key space after PBS. It is a necessary post-processing step in TFHE evaluation.
    \item \textbf{Decompose:} Decompose is used to represent a ciphertext as multiple small-magnitude components under the gadget base, so as to support subsequent external-product and key-switching operations while controlling noise growth.
\end{itemize}

\begin{table}
\centering
  \caption{TFHE notations and parameters}
  \label{tab:parameters}
  \begin{tabular}{cccl}
    \toprule
    Symbol&Description\\
    \midrule
    $p,\;q,\;Q$& Plaintext modulus; (R)LWE ciphertext modulus\\
    $\mathbb{Z}_p$, $\mathbb{Z}_q$, $\mathbb{Z}_Q$&Ring of integers modulo $p$, $q$ and $Q$\\
    $n,\;N,\;\lambda$ & LWE dimension; Ring dimension; Security level\\
    $\Delta,\;\mathbf{s}$& Scaling factor, LWE secret key \\
    $m,\;e$ & Plaintext message; Cryptographic noise \\
    $ct$, $\phi_{\mathbf{s}}(ct)$ & LWE ciphertext; Ciphertext phase \\
    $B_{ks}$, $B_g$ & Key Switching base; Gadget base \\
  \bottomrule
\end{tabular}
\end{table}

\section{Fault Model}
\label{sec:fault_model}
We focus on transient hardware faults during the server-side TFHE evaluation. Given that modern server CPUs widely employ established Error Correction Codes (ECC)~\cite{ecc} to protect against memory-level faults, our analysis exclusively targets computational faults. 
We emulate these faults through software-level fault injection based on the widely accepted single-bit flip (SBF) fault model~\cite{SBF1,SBF2,SBF3}, which has been recently adopted in FHE contexts~\cite{glitchfhe,reliafhe}. 
Let $ct_{out}=\mathrm{Eval}(f,ct)$ denote the fault-free output of evaluating a TFHE circuit $f$ on input ciphertext $ct$. During evaluation, an SBF fault perturbs an intermediate ciphertext state $\tilde{ct}$ into $\tilde{ct}'=\tilde{ct}+\delta$, where $\delta$ denotes the local perturbation induced by the fault; under the binary representation, a flip of the j-th bit corresponds to $\delta=\pm 2^j$. As this perturbation propagates through subsequent computation, the fault-affected output can be written as $ct'_{out}=\mathrm{Eval}(f,ct;\delta)$. By comparing the decrypted outputs $\mathrm{Dec}(ct_{out})$ and $\mathrm{Dec}(ct'_{out})$, we analyze the impact of faults on the ciphertext phase and the final decrypted output, and further characterize their propagation behavior throughout TFHE evaluation.

\section{Characterizing fault behavior in TFHE Evaluation}
In this section, we aim to answer two critical questions: \textbf{1) whether an SBF fault in TFHE is severe enough to necessitate explicit protection} and \textbf{2) whether fault propagation follows exploitable rules for later application deployment.} To achieve the first objective, we conduct 100000 experiments, each injecting one SBF fault, on both the evaluation-domain (NTT-domain) and coefficient-domain (non-NTT-domain) stages under various PBS gates, input combinations, and encryption parameters. The results indicate that even an SBF fault can have non-negligible effects across all stages, with NTT-domain faults statistically randomizing the PBS output. To achieve the second objective, we perform another 100000 experiments across six representative homomorphic gate pairs under diverse configurations to identify and verify the underlying fault propagation mechanisms. Our analysis shows that fault propagation across TFHE gates needs to be understood through the underlying LUT mapping mechanics rather than conventional Boolean logic.

\subsection{Fault Effects in a Single TFHE Gate}
\subsubsection{\textbf{Fault Effects in NTT-Domain Stages}} Most operations (nearly 70\%) in TFHE reside in the NTT domain~\cite{trinity}, because performing polynomial multiplications there is more efficient than in the coefficient domain. However, faults that occur in the NTT domain can be highly destructive. A key property of NTT-domain faults is that a local perturbation becomes globally diffused after the subsequent inverse transform. Let $\hat h=[\hat h_0,\hat h_1,\ldots,\hat h_{N-1}]$ denote a polynomial in the NTT domain. Its inverse NTT is
\begin{equation}
h_j=N^{-1}\sum_{k=0}^{N-1}\hat h_k\omega_{2N}^{-(2k+1)j}, \qquad j=0,1,\ldots,N-1.
\end{equation}
Now, consider a single-bit perturbation at location $k'$, which changes $\hat h_{k'}$ to $\hat h_{k'}+\delta$, the output becomes
\begin{equation}
\begin{aligned}
h'_j
&=N^{-1}\sum_{k=0}^{N-1}\hat h_k\omega_{2N}^{-(2k+1)j}
  +N^{-1}\delta\omega_{2N}^{-(2k'+1)j} \\
&=h_j+N^{-1}\delta\omega_{2N}^{-(2k'+1)j},\qquad j=0,1,\ldots,N-1 .
\end{aligned}
\end{equation}
This expression shows that although the SBF fault is injected at only one NTT-domain location, its perturbation spreads to every coefficient-domain output after the inverse NTT.

\begin{figure}[t]
    \centering
    \includegraphics[width=\linewidth]{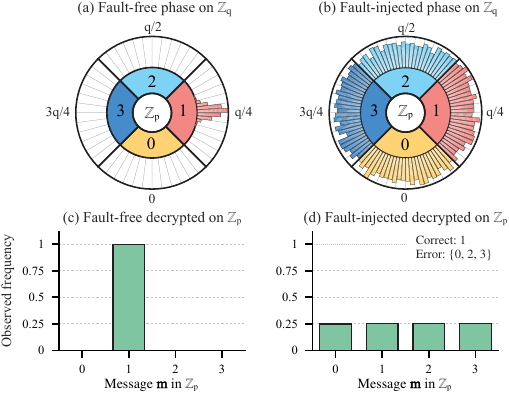}
    \caption{(a), (b): Histograms of fault-free and fault-injected ciphertext phase distributions over $\mathbb{Z}_q$. (c), (d): Histograms of the corresponding decrypted plaintext distributions over $\mathbb{Z}_p$ for $p=4$.}
    \label{fig:fault_effects}
\end{figure}

To quantify fault effects, we conduct large-scale fault injection experiments across diverse TFHE Boolean gates (OR, AND, XOR, NOR, NAND, XNOR), input combinations ($00,01,10,11$), and FHE parameter sets (Set A, Set B, Set C defined in Table~\ref{tab:openfhe_params}). Fig.~\ref{fig:fault_effects} shows one representative case OR(0,1). Under fault-free execution, the ciphertext phase stays around the encoded message value $\Delta m$ and exhibits a locally Gaussian-like distribution. However, under SBF fault-injection, the ciphertext phase becomes approximately uniformly distributed over $\mathbb{Z}_q$. 
Consequently, the decrypted outputs become nearly random in the plaintext space $\mathbb{Z}_p$, rather than remaining at the correct Boolean value. This statistical behavior is consistently observed in all settings evaluated. Our experiments show that the decryption error rate is approaching 75\% for $p=4$ and 93.75\% for $p=16$. 

\subsubsection{\textbf{Fault Effects in Non-NTT-Domain Stages}}
For completeness, we also conduct large-scale experiments targeting non-NTT-domain stages, with one SBF fault injected in each trial. Faults in these stages have a weaker yet non-negligible impact compared with NTT-domain faults: the average decryption error rate is around 10\%. We attribute this difference to two factors. First, non-NTT-domain faults are not spread to all coefficient positions through a subsequent inverse transform. Second, some non-NTT-domain operations, like Decompose, inherently discard the LSBs of input ciphertext, masking faults within these portions before they can affect subsequent computation.

\subsection{Fault Propagation Across TFHE Boolean Gates}
The above two subsections characterize fault effects in different stages of TFHE evaluation, but they do not directly answer a more critical question: how do faults actually propagate across TFHE Boolean gates? Unlike conventional digital circuits, where corrupted gate outputs remain confined to the Boolean domain $\{0,1\}$, a faulted PBS output in TFHE can decrypt to an anomalous non-Boolean value in $\mathbb{Z}_p$ (e.g., 2 or 3). Since standard Boolean logic cannot account for such non-binary states, fault propagation needs to be characterized through the underlying homomorphic LUT semantics.

Table~\ref{tab:rules} summarizes these underlying LUT-semantic rules for TFHE Boolean gates. For a fault-affected ciphertext $ct_1$, the downstream gate first performs the homomorphic arithmetic operation with another input $ct_2$, followed by a PBS that maps the result according to gate-specific intervals. To verify these rules, we evaluate several representative gate pairs across three parameter sets listed in Table~\ref{tab:openfhe_params}. For each pair of gates (e.g., AND$\rightarrow$OR), we perform repeated trials, each injecting one SBF fault during the upstream PBS, and compare the resulting downstream outputs against the predictions derived from Table~\ref{tab:rules}. As summarized in Table~\ref{tab:rule_validation}, the observed fault propagation aligns with our LUT-semantic rules in over 99\% of cases across all tested configurations. The remaining mismatches occur primarily when the faulty ciphertext lies near the decryption-correctness boundary, such that the additional noise introduced by the next PBS causes the result to deviate from the ideal LUT mapping.

The LUT-semantic rules also explain why TFHE is susceptible to SDC. Since the downstream PBS remaps anomalous non-Boolean values back into valid Boolean outputs, it masks the underlying abnormality. Consequently, when an intermediate fault propagates to the output of a homomorphic circuit, the client obtains a legal plaintext upon decryption, yet cannot determine whether the result is correct.

\begin{table}
  \caption{LUT-Semantic Propagation Rules for TFHE}
  \label{tab:rules}
  \centering
  \begin{tabular}{ccll}
    \toprule
    Gate&Computation&Maps to 1&Maps to 0\\
    \midrule
    OR & $ct_1+ct_2$& [q/8, 5q/8)& [-3q/8, q/8)\\
    AND & $ct_1+ct_2$& [3q/8, 7q/8)& [-q/8, 3q/8)\\
    XOR & $2(ct_1+ct_2)$& [q/4, 3q/4)& [-q/4, q/4)\\
    NOR & $ct_1+ct_2$& [-3q/8, q/8)& [q/8, 5q/8)\\
    NAND & $ct_1+ct_2$& [-q/8, 3q/8)& [3q/8, 7q/8)\\
    XNOR & $2(ct_1+ct_2)$& [-q/4, q/4)& [q/4, 3q/4)\\

  \bottomrule
\end{tabular}
\end{table}

\begin{table}
  \caption{Validation under different settings}
  \label{tab:rule_validation}
  \centering
  \begin{tabular}{cccc}
    \toprule
    Adjacent-gate pair & Set A & Set B & Set C \\
    \midrule
    AND$\rightarrow$OR  & 99.3\% & 99.1\% & 99.4\% \\
    AND$\rightarrow$XOR & 99.2\% & 99.1\% & 99.3\% \\
    XOR$\rightarrow$OR  & 99.4\% & 99.2\% & 99.5\% \\
    XOR$\rightarrow$AND & 99.1\% & 99.5\% & 99.2\% \\
    NAND$\rightarrow$OR & 99.3\% & 99.1\% & 99.4\% \\
    NOR$\rightarrow$XOR & 99.4\% & 99.2\% & 99.3\% \\
    \bottomrule
  \end{tabular}
\end{table}
\section{Framework of ResiliTFHE} 

\begin{figure*}[t]
    \centering
    \includegraphics[width=\linewidth]{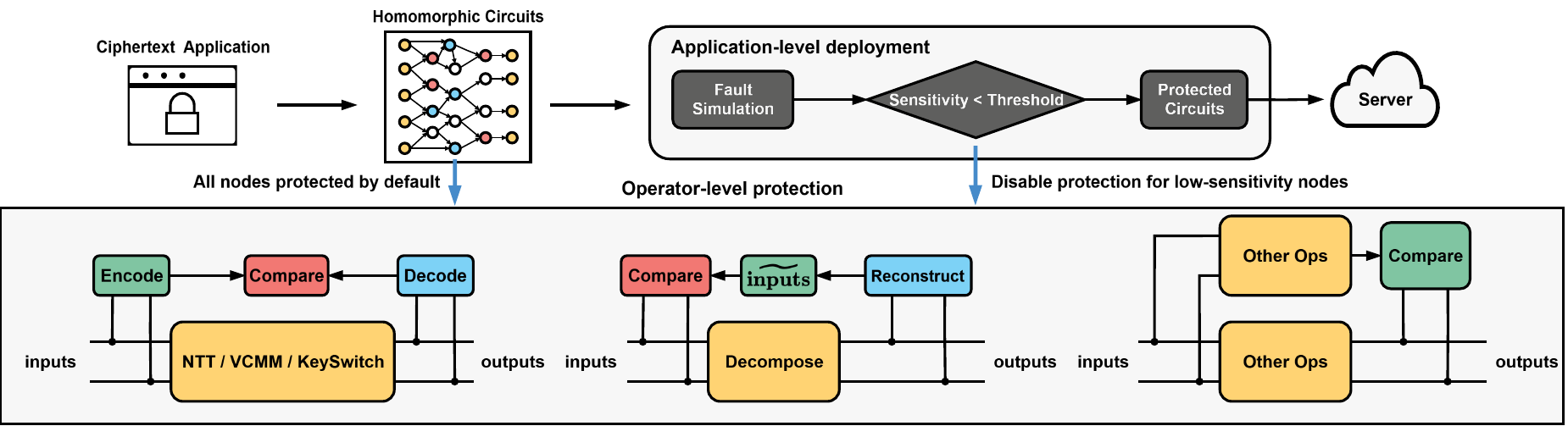}
    \caption{Workflow of the ResiliTFHE framework.}
    \label{fig:framework}
\end{figure*}

As shown in Fig.~\ref{fig:framework}, we design ResiliTFHE, a protection framework for TFHE evaluation on CPUs that integrates an operator-level protection scheme with a sensitivity-aware application-level deployment mechanism. 
By default, all nodes in the homomorphic circuit are fully protected. This complete protection is built on an operator-level error detection scheme. Specifically, we develop dedicated protection methods for the four performance-critical operators of TFHE: the NTT, VCMM, and KeySwitch operators are protected using ABFT, while Decompose is protected using algebraic reconstruction. 
The remaining operations account for only approximately 1\% of the entire TFHE evaluation and are protected by dual modular redundancy (DMR)~\cite{dmr}. Detailed protection implementations are provided in Section~\ref{sec:operation}.

At the application level, we further propose a sensitivity-aware deployment mechanism that selectively protects PBS nodes based on their fault sensitivity. In brief, we perform fault simulation on the homomorphic circuit to compute the sensitivity of each gate node. If the sensitivity of a node falls below a user-defined threshold, it indicates that a fault occurring at that node has a low impact on the output of the ciphertext circuit. Consequently, when deploying the ciphertext program to the server, we omit operator-level protection for such nodes, thus further reducing the error detection overhead of end-to-end applications. The detailed deployment mechanism is described in Section~\ref{sec:application}.

\section{Operator-Level Protection}\label{sec:operation}
ABFT is a widely used error-detection technique that does not rely on re-execution; instead, it encodes the inputs and decodes the outputs of an algorithm, and detects errors by checking the consistency between the two~\cite{abft}. 
However, efficiently integrating ABFT into TFHE CPU implementations remains challenging: \textbf{directly applying naive ABFT-based error detection introduces substantial performance overhead.} For instance, a naive ABFT NTT incurs more than 30\% overhead compared with its unprotected counterpart~\cite{reliafhe}.
This indicates that practical TFHE error detection on CPUs requires specialized optimization. In the remainder of this section, we first present the key observations and methodology behind our design, and then detail the protection implementations for the four performance-critical TFHE operators.

\subsection{Observations and Methodology}\label{sec:optimization}

Efficiently applying ABFT to TFHE on CPUs is challenging because the checking overhead arises from multiple sources, including checksum preparation, modular checksum arithmetic, and additional ciphertext traversals. To address these costs, we develop three complementary optimizations for ABFT-protected TFHE operators: offline checksum pre-design, precomputation, and layout matching; segmented lazy reduction; and operator fusion. The following subsections present the observations that motivate these optimizations and the corresponding methodologies.


\subsubsection{Reuse and Layout Matching of ABFT Checksum Coefficients}
\begin{figure*}[t]
    \centering
    \includegraphics[width=\linewidth]{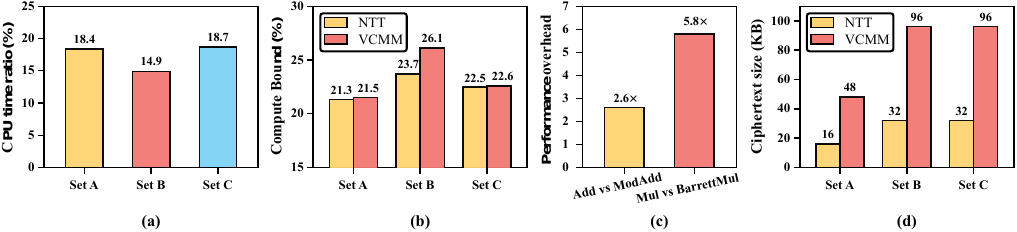}
    \caption{(a) Online rearrangement overhead for NTT error detection. (b) Bottleneck analysis results. (c) Comparison of plain arithmetic operations and modular arithmetic operations (d) The size of the ciphertext under different configurations.}
    \label{fig:observation}
\end{figure*}

\paragraph{\textbf{Observation}} The four TFHE performance-critical operators are repeatedly invoked during ciphertext evaluation. Although input and output vary across invocations, the checksum coefficients used for ABFT encoding and decoding should remain fixed once the parameters and secret key are instantiated; otherwise, they must be regenerated for every check, introducing additional online overhead. Moreover, exploiting this opportunity also requires layout matching: if the order of these coefficients does not align with the native access pattern of the protected operator, extra online rearrangement becomes necessary. 
As shown in Fig.~\ref{fig:observation}(a), if this layout mismatch is left unaddressed, online rearrangement consumes at least 14.9\% of the CPU time in NTT error detection under the configurations listed in Table~\ref{tab:openfhe_params}.

\paragraph{\textbf{Methodology}}
Guided by this observation, we do not treat ABFT checksum coefficients as readily available, but instead tailor their design to the characteristics of each protected TFHE operator. Specifically, once a TFHE configuration is instantiated, its parameter set, secret key, and other related constants remain fixed; therefore, we construct the checksum coefficients from these invariants and precompute them offline, so that they can be directly reused across repeated invocations without online regeneration. We further pre-arrange the checksum coefficients according to the native access order of the protected operator, thereby avoiding extra index remapping or rearrangement at runtime. In summary, this methodology is realized through the pre-designed, precomputed, and pre-arranged checksum coefficients in our protected TFHE operators, as detailed in Section~\ref{sec:implementation}.


\subsubsection{Compute-Bound and Modular-Arithmetic-Heavy ABFT\hspace{-1.5pt}}
\paragraph{\textbf{Observation}} NTT and VCMM dominate TFHE evaluation, together accounting for nearly 80\% of the total execution time according to Fig.~\ref{fig:execution_overhead}. Therefore, we use Intel VTune~\cite{vtune} to further analyze the bottlenecks of error detection for these two operators, and find that, as shown in Fig.~\ref{fig:observation}(b), the ABFT path exhibits clear compute-side pressure, with the Compute Bound metric ranging from 20\% to 26\% across the evaluated parameter sets. Moreover, since TFHE computes on the discretized torus, the ABFT checksum evaluation uses modular additions and multiplications rather than plain integer arithmetic~\cite{binfhe,SoK}. As shown in Fig.~\ref{fig:observation}(c), our microbenchmark results further show that native 64-bit arithmetic is substantially cheaper than modular arithmetic: plain addition is 2.6$\times$ as fast as modular addition, and plain multiplication is 5.8$\times$ as fast as Barrett modular multiplication.
\paragraph{\textbf{Methodology}} Guided by this observation, we propose a segmented lazy-reduction optimization. A checksum evaluation can generally be written as $C=\sum_{i=0}^{N-1} x_i y_i \bmod Q,$ where $x_i$ denotes the data term to be checked and $y_i$ is the corresponding checksum coefficient. Instead of performing modular multiplication and modular addition, we utilize a $W$-bit unsigned accumulator to aggregate the intermediate checksum terms and defer the modular reduction to the end of each segment. Specifically, for a checksum involving $N$ terms, we divide the accumulation into segments of length at most $L$ to balance performance and risk of overflow. To ensure that the accumulated value does not overflow the $W$-bit accumulator, the segment length $L$ must satisfy the following:
\begin{equation}
(Q-1) + L \cdot (Q-1)^2 \le 2^W - 1,
\end{equation}
where $(Q-1)$ represents the maximum possible value of a previously reduced partial sum, and $(Q-1)^2$ is the upper bound of a single multiplication term $x_iy_i$. Consequently, the maximum safe segment length is
\begin{equation}
L_{\max} = \left\lfloor \frac{2^W - Q}{(Q-1)^2} \right\rfloor.
\end{equation} 
This transformation reduces the number of modular reductions from $2N-1$ to only $\lceil N/L_{\max}\rceil$. In particular, when the accumulator is wide enough to hold the entire unreduced checksum, i.e., $N(Q-1)^2 \le 2^W-1,$ all $N$ products can be accumulated in a single segment and only one modular reduction is required at the end. As a result, checksum computation becomes a wide-accumulator multiply-accumulate sequence with substantially fewer modular reductions, significantly lowering arithmetic cost while preserving correctness.

\subsubsection{Ciphertext-Scale Data Access and Operator Fusion}
\paragraph{\textbf{Observation}} The ciphertext data accessed by ABFT are nontrivial in size: in our evaluated configurations, NTT and VCMM require access to 16 KB to 96 KB of ciphertext data, as shown in Fig.~\ref{fig:observation}(d). If ABFT encoding and decoding are implemented as standalone stages outside the protected operator, the checking path must traverse these ciphertext objects again, introducing additional data traversals and loads. 
\paragraph{\textbf{Methodology}}
Guided by this observation, we adopt an operator-fusion optimization for ABFT checksum evaluation. Specifically, we embed ABFT encoding and decoding directly into the natural execution flow of the protected operator. In this way, the checking path can directly reuse data already residing in registers or cache, thereby avoiding additional traversals and data loads.


\subsection{Operator-Specific Protection Design}\label{sec:implementation}
\subsubsection{\textbf{NTT Protection}}
\begin{figure*}[t]
    \centering
    \includegraphics[width=\linewidth]{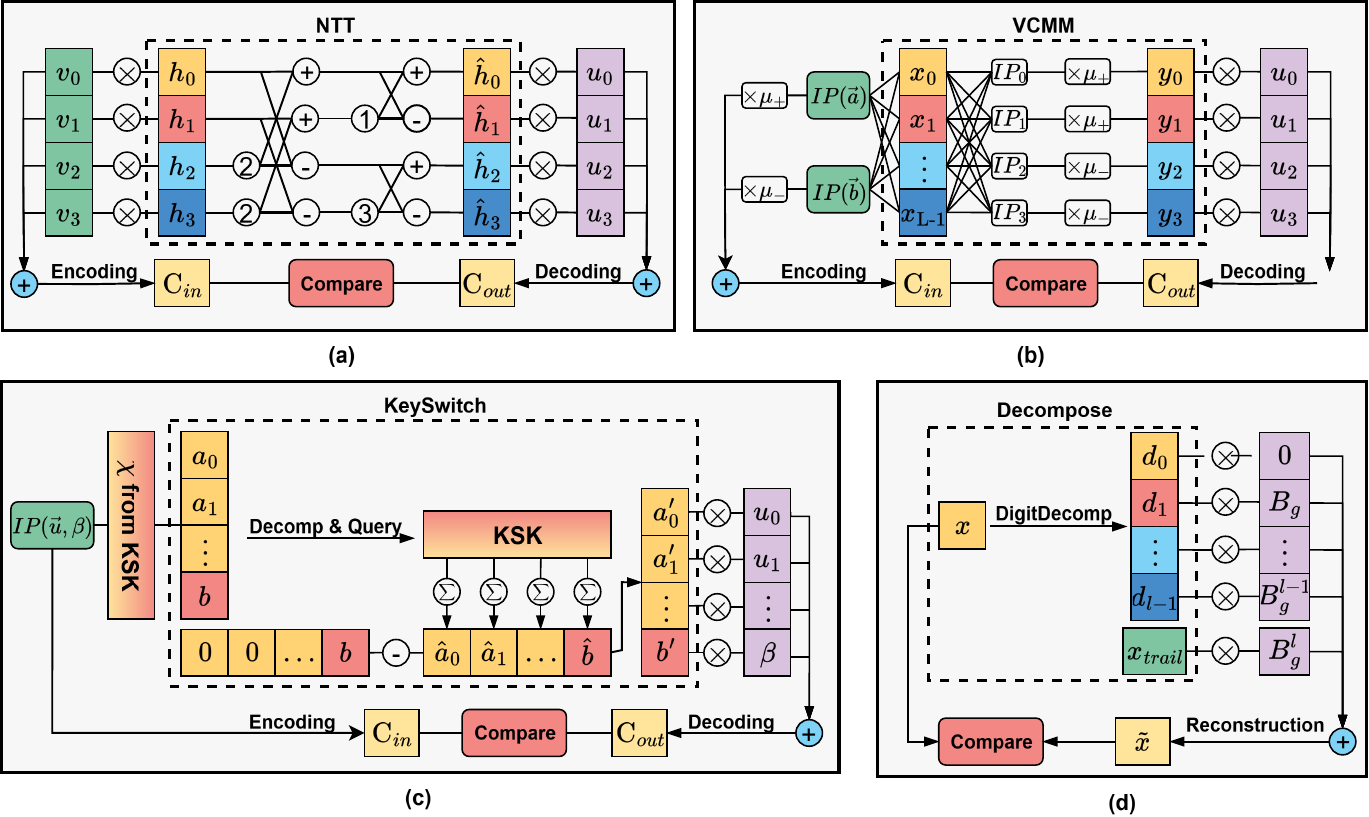}
    \caption{Protection for performance-critical operators: (a) NTT; (b) VCMM; (c) KeySwitch; (d) Decompose.}
    \label{fig:op_implementation}
\end{figure*}

Fig.~\ref{fig:op_implementation}(a) illustrates the ABFT design for NTT. Formally, the NTT operator can be expressed as a linear transformation over $\mathbb{Z}_Q^N$. Given an input $\mathbf{h} \in \mathbb{Z}_Q^N$, the output $\hat{\mathbf{h}}$ is obtained by
\begin{equation}
\hat{\mathbf{h}}=\mathbf{A}\mathbf{h},
\label{eq:ntt_matrix_form}
\end{equation}
where $\mathbf{A} \in \mathbb{Z}_Q^{N \times N}$ is the NTT transformation matrix, whose entries are powers of a primitive root of unity modulo $Q$.

To protect NTT, we assign checksum coefficients $\mathbf{v},\mathbf{u}\in\mathbb{Z}_Q^N$ for input encoding and output decoding, respectively, where $\mathbf{u}=\mathbf{v}\mathbf{A}^{-1}$.
We define the input-side and output-side checksums, respectively, as
\begin{equation}
C_{\mathrm{in}} := \mathbf{v} \mathbf{h}, \qquad
C_{\mathrm{out}} := \mathbf{u} \hat{\mathbf{h}} = \mathbf{u} \mathbf{A} \mathbf{h}.
\end{equation}
Through direct mathematical substitution, we have $C_{\mathrm{in}}=C_{\mathrm{out}}$ in the fault-free case; any mismatch indicates a fault during NTT execution.

To reduce checksum overhead, we fix the encoding vector as $\mathbf{v}=\mathbf{1}$, i.e., the all-one vector. Following Abdelmonem et al.~\cite{NTT1}, this choice satisfies the SBF-fault detectability condition for the NTT parameters considered here. Since $\mathbf{v}$ and $\mathbf{u}$ depend only on the NTT parameters and twiddle-factor configuration, they are invariant between repeated invocations of TFHE and can therefore be precomputed offline. Moreover, since the protected NTT is implemented as a Cooley--Tukey butterfly network whose outputs are produced in bit-reversed order, we pre-arrange $\mathbf{u}$ into the corresponding bit-reversed layout, denoted by $\mathbf{u}_{\mathrm{br}}$, thereby eliminating the need for online data rearrangement.

The Algorithm~\ref{alg:ntt_check} shows the implementation of protected NTT. For brevity, we focus on the forward NTT here; the protected iNTT is implemented in an analogous manner. The input-side checksum (Line~6) is fused to the first butterfly stage, where the loaded input pair is accumulated directly in $C_{\mathrm{in}}^{acc}$. Since $\mathbf{v}=\mathbf{1}$, this encoding step uses plain additions during the loop and performs a lazy modular reduction (Line~18). Similarly, the output-side checksum (Line~14) is fused to the last butterfly stage, where $\hat{h}_{2i}\times u_{\mathrm{br}}[2i]+\hat{h}_{2i+1}\times u_{\mathrm{br}}[2i+1]$ accumulates in $C_{\mathrm{out}}^{acc}$. Since operator fusion introduces shared loop-control dependencies, we additionally protect the loop indices with DMR checks (Line~5 and 12).

\begin{algorithm}[t]
\caption{ABFT-Protected NTT}
\label{alg:ntt_check}
\begin{algorithmic}[1]
\item[] \textbf{Notation:} primitive 2N-th root of unity $\omega_{2N}$ modulo $Q$
\item[] \textbf{Precomputed:} $\mathbf{u}_{\mathrm{br}}$
\item[] \textbf{Input:} $\mathbf{h}\in\mathbb{Z}_Q^N$ and twiddle-factor table $\boldsymbol{\omega}$
\item[] \textbf{Output:} $\hat{\mathbf{h}}$
\sethlcolor{myGray}
\STATE \textbf{procedure} \textsc{Protected-NTT}($\mathbf{h}$)
\STATE \quad $j_\text{shadow},\;i_\text{shadow},\;C_{\mathrm{in}}^{acc},\; C_{\mathrm{out}}^{acc}\gets 0,\;0,\;0,\;0$
\STATE \quad \textbf{for} $j=0$ \textbf{to} $N/2-1$ \textbf{do} \hfill // 1st butterfly stage
\STATE \qquad load $(h_j,\;h_{j+N/2})$
\sethlcolor{myYellow}
\STATE \qquad \hl{\textbf{assert} $j=j_{\text{shadow}}$} \hfill // DMR check
\sethlcolor{myGray}
\STATE \qquad \hl{$C_{\mathrm{in}}^{acc}\gets C_{\mathrm{in}}^{acc}+h_j+h_{j+N/2}$}
\STATE \qquad $\textsc{ButterFly}(\mathbf{h}, \boldsymbol{\omega})$
\STATE \qquad $j_\text{shadow}\gets j_\text{shadow}+1$
\STATE \quad \textbf{end for}
\STATE \quad $\textsc{Middle-Butterfly-Stages}(\mathbf{h}, \boldsymbol{\omega})$
\STATE \quad \textbf{for} $i=0$ \textbf{to} $N/2-1$ \textbf{do} \hfill // Nth butterfly stage
\sethlcolor{myYellow}
\STATE \qquad \hl{\textbf{assert} $i=i_{\text{shadow}}$} \hfill // DMR check
\sethlcolor{myGray}
\STATE \qquad $(\hat{h}_{2i}, \hat{h}_{2i+1}) \gets \textsc{ButterFly}(\mathbf{h}, \boldsymbol{\omega})$
\STATE \qquad \hl{$C_{\mathrm{out}}^{acc}\gets C_{\mathrm{out}}^{acc}+\hat{h}_{2i}\times u_{\mathrm{br}}[2i]+\hat{h}_{2i+1}\times u_{\mathrm{br}}[2i+1]$}
\STATE \qquad write $(\hat{h}_{2i},\hat{h}_{2i+1})$ to $\hat{\mathbf{h}}$
\STATE \qquad $i_\text{shadow}\gets i_\text{shadow}+1$
\STATE \quad \textbf{end for}
\STATE \quad \hl{$(C_{\mathrm{in}}, C_{\mathrm{out}})\gets (C_{\mathrm{in}}^{acc}, C_{\mathrm{out}}^{acc}) \bmod Q$}\; // lazy reduction
\sethlcolor{myYellow}
\STATE \quad \hl{\textbf{assert} $C_{\mathrm{in}}=C_{\mathrm{out}}$} \hfill // ABFT check 
\STATE \quad \textbf{return} $\hat{\mathbf{h}}$
\STATE \textbf{end procedure}
\end{algorithmic}
\end{algorithm}

\subsubsection{\textbf{VCMM Protection}}
Fig.~\ref{fig:op_implementation}(b) illustrates the ABFT design for VCMM. Formally, the VCMM operator generates four branch outputs $y_t$ ($t\in\{0,1,2,3\}$), which are subsequently used to update the accumulator during blind rotation. Its mathematical formulation is
\begin{equation}
y_t=\left(\sum_{i=0}^{L-1} x_i \odot \mathbf{bsk}_{t,i}\right)\odot \mu_t,
\end{equation}
where $\mathbf{x}=(x_0,x_1,\dots,x_{L-1})$ is the input polynomial vector and $\odot$ denotes component-wise modular multiplication, $\mathbf{bsk}_{t,i}$ is the $i$-th bootstrapping-key polynomial used by the $t$-th branch, and $\mu_t$ is the NTT-domain modulation polynomial, with $\mu_t=\mu_{+}$ for $t\in\{0,1\}$ and $\mu_t=\mu_{-}$ for $t\in\{2,3\}$. 

To protect VCMM, we construct an ABFT checksum relation between the input polynomials and the four branch outputs. Let $\mathbf{u}=(u_0,u_1,u_2,u_3)\in\mathbb{Z}_Q^4$ be nonzero decoding checksum coefficients. The input-side and output-side checksums $C_{in}$, $C_{\mathrm{out}}$ can be defined as
\begin{subequations}
\begin{align}
C_{\mathrm{in}} &:= \left(\sum_{i=0}^{L-1} x_i \odot \mathbf{a}_i\right)\odot \mu_{+} + \left(\sum_{i=0}^{L-1} x_i \odot \mathbf{b}_i\right)\odot \mu_{-} \label{eq:2A}\\
C_{\mathrm{out}} &:= \sum_{t=0}^{3}u_t y_t 
\end{align}
\end{subequations}
where the encoding checksum coefficients are formulated as $\mathbf{a}_i=u_0\mathbf{bsk}_{0,i}+u_1\mathbf{bsk}_{1,i}$ and 
$\mathbf{b}_i=u_2\mathbf{bsk}_{2,i}+u_3\mathbf{bsk}_{3,i}$. Since $\mathbf{a}$ and $\mathbf{b}$ depend only on the fixed $\mathbf{u}$ and bootstrapping key, they can be precomputed offline. In contrast, $\mu_{+}$ and $\mu_{-}$ are not incorporated into $\mathbf{a}_i$ and $\mathbf{b}_i$, because they are constructed from the input ciphertext during blind rotation and therefore vary between VCMM invocations. Through direct mathematical substitution, we have $C_{\mathrm{in}}=C_{\mathrm{out}}$ in the fault-free case; any mismatch indicates a fault during VCMM execution.

Under our SBF fault model, the four VCMM branches are computed separately, so a fault occurring in one branch-local computation only affects one branch output. If a nonzero error $\Delta y_t$ occurs in the $t$-th branch, it leads to $C_{\mathrm{out}} = C_{\mathrm{in}} + u_t \Delta y_t$, indicating a mismatch between the output and input-side checksums. In our implementation, we fix the decoding coefficients as $\mathbf{u}=\mathbf{1}$, which simplifies the output-side checksum from modular multiply-accumulate operations to modular additions and thereby reduces overhead.

The Algorithm~\ref{alg:vcmm_check} shows the implementation of protected VCMM. The input-side checksum (Line~5) is fused into the VCMM loop, where $c_0$ and $c_1$ are accumulated for subsequent checksum formation and $\otimes$ denotes element-wise plain multiplication rather than modular multiplication. At Line~8, $c_0$ and $c_1$ are lazily reduced modulo $Q$, then combined with $\mu_+$ and $\mu_-$ through element-wise plain multiplication to form the input-side checksum $C_{\mathrm{in}}$. After the four branch outputs $y_0,y_1,y_2,y_3$ are generated, the output-side checksum $C_{\mathrm{out}}$ is computed by element-wise plain additions, since $\mathbf{u}=\mathbf{1}$. Before comparison, both $C_{\mathrm{in}}$ and $C_{\mathrm{out}}$ undergo a final modular reduction (Line~11). We additionally insert a DMR check (Line~6) to protect the shared loop-control dependencies introduced by operator fusion and to prevent control-flow faults from propagating across branch computations.

\begin{algorithm}[t]
\caption{ABFT-Protected VCMM}
\label{alg:vcmm_check}
\begin{algorithmic}[1]
\item[] \textbf{Notation:} modulus $Q$; length $L$
\item[] \textbf{Precomputed:} $\mathbf{a},\mathbf{b}$
\item[] \textbf{Input:} $\mathbf{x}=(x_0,\dots,x_{L-1})$; $\mathbf{bsk}$; $\mathbf \mu_{+}$; $\mathbf \mu_{-}$
\item[] \textbf{Output:} $\mathbf{y}=(y_0,y_1,y_2,y_3)$
\sethlcolor{myGray}
\STATE \textbf{procedure} \textsc{Protected-VCMM}$(\mathbf{x},\mathbf{bsk},\mu_{+},\mu_{-})$
\STATE \quad $c_0\gets0$, $c_1\gets0$, $i_\text{shadow}\gets 0$
\STATE \quad \textbf{for} $i=0$ \textbf{to} $L-1$ \textbf{do}
\STATE \qquad $\mathbf {t[:][i]}\gets {x_i}\odot \mathbf{bsk}_{i}$
\STATE \qquad \hl{$c_0\gets c_0 + x_i\otimes a_i,\; c_1 \gets c_1 + x_i\otimes b_i$}
\sethlcolor{myYellow}
\STATE \qquad \hl{\textbf{assert} $i=i_{\text{shadow}}$} \hfill // DMR check
\sethlcolor{myGray}
\STATE \quad \textbf{end for}
\STATE \quad \hl{$C_{\mathrm{in}}\gets(c_0\bmod Q)\otimes\mu_+ + (c_1\bmod Q)\otimes\mu_-$}
\STATE \quad $\mathbf y\gets (t[0]\odot\mu_{+},t[1]\odot\mu_{+},t[2]\odot\mu_{-},t[3]\odot\mu_{-})$
\sethlcolor{myGray}
\STATE \quad \hl{$C_{\mathrm{out}}\gets y_0+y_1+y_2+y_3$}
\STATE \quad \hl{$C_{\mathrm{in}},\, C_{\mathrm{out}} \gets C_{\mathrm{in}}\bmod Q,\; C_{\mathrm{out}}\bmod Q$}
\sethlcolor{myYellow}
\STATE \quad \hl{\textbf{assert} $C_{\mathrm{in}}=C_{\mathrm{out}}$} \hfill // ABFT check
\STATE \quad \textbf{return} $\mathbf{y}=(y_0,y_1,y_2,y_3)$
\STATE \textbf{end procedure}
\end{algorithmic}
\end{algorithm}

\subsubsection{\textbf{KeySwitch Protection}}
Fig.~\ref{fig:op_implementation}(c) illustrates the ABFT design for KeySwitch. Formally, the KeySwitch operator generates the output ciphertext $(\mathbf{a}',b')$ as:
\begin{equation}
(\mathbf{a}',b') = (\mathbf{0},b) - \sum_{i=0}^{N-1}\sum_{j=0}^{d_{ks}-1} \mathbf{K}_{i,j,d_{i,j}},
\end{equation}
where $d_{i,j}$ denotes the base-$B_{ks}$ digits of the input component $a_i$, and $\mathbf{K}_{i,j,v}\in\mathbb{Z}_Q^{n}\times\mathbb{Z}_Q$ is the switching-key entry associated with digit value $v=d_{i,j}$.

To protect KeySwitch, we assign nonzero checksum coefficients $\mathbf{u}\in\mathbb{Z}_Q^n$ and $\beta\in\mathbb{Z}_Q$. For each switching-key entry $\mathbf{K}_{i,j,v}$, it consists of an $n$-dimensional vector part and a scalar part, denoted by $(\mathbf{K}^{\mathrm{vec}}_{i,j,v}, K^{\mathrm{scal}}_{i,j,v})$. We then construct the checksum coefficients:
\begin{equation}
\chi_{i,j,v} := \langle \mathbf{u}, \mathbf{K}^{\mathrm{vec}}_{i,j,v}\rangle + \beta K^{\mathrm{scal}}_{i,j,v} \pmod Q.
\label{eq:chijv}
\end{equation} Since the switching-key entries are fixed once the TFHE environment is instantiated, the corresponding \(\chi_{i,j,v}\) values can be precomputed offline and stored in the same layout as the switching-key entries. The input-side and output-side checksums are then defined as
\begin{equation}
C_{\mathrm{in}} := \beta b - \sum_{i,j} \chi_{i,j,d_{i,j}}, \qquad
C_{\mathrm{out}} := \langle \mathbf{u}, \mathbf{a}'\rangle + \beta b'.
\end{equation} 
Substituting Eq.~(\ref{eq:chijv}) into $C_{\mathrm{out}}$ yields
\begin{displaymath}
C_{\mathrm{out}} = \beta b - \sum_{i,j} \bigl( \langle \mathbf{u}, \mathbf{K}^{\mathrm{vec}}_{i,j,d_{i,j}}\rangle + \beta K^{\mathrm{scal}}_{i,j,d_{i,j}} \bigr) = C_{\mathrm{in}}.
\end{displaymath}
Thus, in the fault-free case, we have $C_{\mathrm{in}} = C_{\mathrm{out}}$; any mismatch indicates a fault during the execution of KeySwitch.

\subsubsection{\textbf{Decompose Protection}}
Fig.~\ref{fig:op_implementation}(d) illustrates the protection design for Decompose.
Formally, the Decompose operator outputs the digit vector $\mathbf{d} = (d_1, \dots, d_{\ell-1})$ from an input $x\in\mathbb{Z}_Q$, while its formulation is given as follows:
\begin{equation}
(d_0, d_1, \dots, d_{\ell-1}) = \mathrm{DigitDecomp}^{B_g,\ell}(x),
\end{equation}
where each digit $d_i \in [0, B_g)$ and the lowest digit $d_0$ is typically omitted from the output. The decomposition satisfies the exact reconstruction identity:
\begin{equation}
x = x_{\text{tail}} \cdot B_g^{\ell} + \sum_{i=0}^{\ell-1} d_i \cdot B_g^{i} \pmod Q,
\end{equation}
with $x_{\text{tail}}$ being the residual quotient.

To protect Decompose, we perform an algebraic reconstruction check. Using the output digits, $d_0$ and the residual $x_{\text{tail}}$ (both $d_0$ and $x_{\text{tail}}$ are available internally during decomposition), we reconstruct $\tilde{x} = x_{\text{tail}} \cdot B_g^{\ell} + \sum_{i=0}^{\ell-1} d_i \cdot B_g^{i} \pmod Q$. In the fault-free case, we have $\tilde{x} = x$; consequently, any mismatch between $\tilde{x}$ and $x$ indicates a fault during the execution of the Decompose operator. Under our SBF fault model, any nonzero fault that perturbs the decomposition result causes $\tilde{x}\neq x$ and is therefore detectable.

\section{Application-level Deployment}
\label{sec:application}
In this section, we first present our observation that even when a fault is injected at a homomorphic gate that causes its underlying plaintext to deviate from the correct value, the fault does not necessarily affect the final output of the circuit. Based on this observation, we then propose a sensitivity-aware application-level deployment mechanism.

Consider a simple homomorphic circuit $\mathrm{AND}(\mathrm{OR}(1,1),0)$ as an example. In fault-free execution, the $\mathrm{OR}$ gate outputs a ciphertext decrypting to $1$, and the final circuit output is $0$. 
Suppose that an SBF fault occurs during the evaluation of the $\mathrm{OR}$ gate and perturbs its output phase so that it falls into the interval corresponding to plaintext $0$. 
When this faulty ciphertext is used as the first input of the downstream gate $\mathrm{AND}$, the LUT-semantic rule in Table~\ref{tab:rules} still maps the result to Boolean $0$. 
Thus, although the intermediate $\mathrm{OR}$ output is corrupted, the fault is masked by the downstream gate and does not affect the final decrypted output.


Based on this observation, we propose a sensitivity-aware application-level deployment mechanism. We define the sensitivity of a TFHE gate $g$ as
\begin{equation}
S_g = \mathbb{E}_{x \in \mathcal{X},\, f \in F}
\left[\mathbb{I}\left(\mathrm{Output}_{faulty} \neq \mathrm{Output}_{correct}\right)\right],
\end{equation}
where $\mathcal{X}$ denotes the input space, $F$ is the fault set, and $\mathbb{I}(\cdot)$ is the indicator function. Here, $S_g$ measures the probability that injecting a fault at gate $g$ leads to an incorrect final circuit output over the input and fault spaces. A larger $S_g$ indicates that the gate $g$ is more critical to end-to-end reliability.

Our mechanism's workflow is as follows: before deploying a ciphertext application to the cloud server, we first perform offline fault simulation to estimate the sensitivity of each gate in the homomorphic circuit. Then, given a user-specified sensitivity threshold $\tau$, we selectively enable operator-level protection in Section~\ref{sec:operation} only for gates whose sensitivities satisfy $S_g \ge \tau$. In this way, highly critical gates receive full protection, while low-sensitivity gates remain unprotected to reduce runtime overhead. This deployment mechanism provides a flexible trade-off between reliability and performance for different application requirements. For applications with strict correctness requirements, $\tau$ can be set to 0, which degenerates to full protection over all gates. In contrast, applications that can tolerate a small residual error rate may choose a larger threshold, thereby reducing the end-to-end protection overhead.

\section{Evaluation}
In this section, we focus mainly on evaluating the reliability and performance of ResiliTFHE. First, based on the SBF fault model defined in Section~\ref{sec:fault_model}, we conduct large-scale fault injection experiments to evaluate the protection capability of our scheme. 
Second, we integrate ResiliTFHE into a widely used library OpenFHE~\cite{OpenFHE} to evaluate the protection overhead introduced by error detection.

\subsection{Evaluation Setup}
\paragraph{\textbf{Reliability}} To evaluate the reliability of our scheme, we perform $10^9$ Monte Carlo simulations~\cite{MonteCarlo} for each protection module, where fault injection locations are randomly selected during TFHE evaluation.

\paragraph{\textbf{Performance}} We evaluated the protection overhead of ResiliTFHE at the application level, the ciphertext level, and the operator level. To evaluate the impact of our optimization methodology (detailed in Section~\ref{sec:optimization}) on the protection overhead, we also conduct an ablation study with the following configurations. 

\paragraph{\textbf{Experimental Configuration}} We implemented our framework based on OpenFHE v1.4.2 in C++17 and compiled it in Release mode with -O3 optimization. All experiments were conducted on a single core of an Intel(R) Xeon(R) Platinum 8358P CPU. 
For application-level benchmarks, we select four open-source TFHE applications from Google Transpiler~\cite{Transpiler} and HEIR~\cite{heir}: 
(1) Integer Square Root, (2) Fibonacci Sequence (up to 32 iterations), (3) K-Means Clustering ($N=5, K=2, d=3$), and (4) Homomorphic Database Analysis (calculating the total salary for employees with monthly earnings exceeding \$4000 within a database of 128 entries).
For ciphertext-level and operator-level experiments, we evaluate the execution latency of TFHE under three parameter sets presented in Table~\ref{tab:openfhe_params}. 
For the ablation study, we use Linux Perf~\cite{perf} at a fixed CPU frequency of 2.6 GHz to collect hardware performance counter values, including cycle and instruction counts.
\begin{table}[htbp]
  \centering
  \caption{TFHE parameter sets for the experiments}
  \label{tab:openfhe_params}
  \begin{tabular}{lccccc}
    \toprule
    Paramset & $log_2Q$ & N & n & $log_2q$ & $\lambda$ \\
    \midrule
    Set A & 27  & 2048 & 503  & 10 & 128 \\
    Set B & 37  & 4096 & 790  & 11 & 192 \\
    Set C & 29  & 4096 & 1076 & 11 & 256 \\
    \bottomrule
  \end{tabular}
\end{table}

\subsection{Experimental Results}
\subsubsection{Reliability Evaluation}
\begin{figure}[t]
    \centering
    \includegraphics[width=\linewidth]{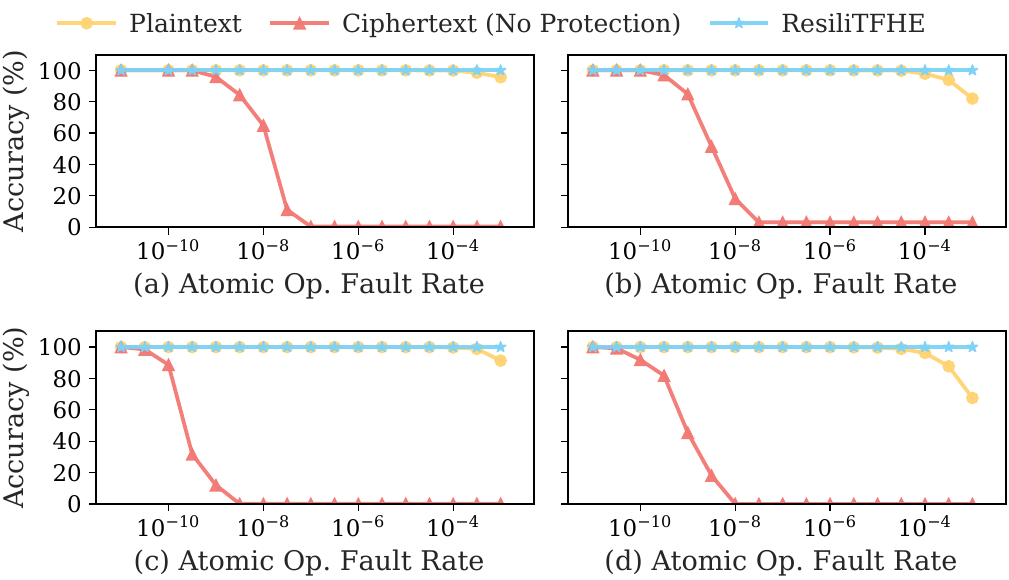}
    \caption{Accuracy comparison across (a) Sqrt, (b) Fibonacci, (c) K-Means, and (d) Data analysis in Homomorphic Database under different protection schemes.}
    \label{fig:application_reliability}
\end{figure}

Fig.~\ref{fig:application_reliability} compares the accuracy of plaintext, unprotected TFHE, and ResiliTFHE as the atomic operation fault rate scales up. While the unprotected scheme exhibits significant vulnerability—with accuracy plunging to near-zero beyond a $10^{-8}$ fault rate in Fig.~\ref{fig:application_reliability}(a-d)—ResiliTFHE remains nearly unaffected by increasing fault rates, with its accuracy curves close to the fault-free baseline, thus showing its end-to-end resilience. 

\subsubsection{Performance Evaluation}
\begin{figure}[t]
    \centering
    \includegraphics[width=\columnwidth]{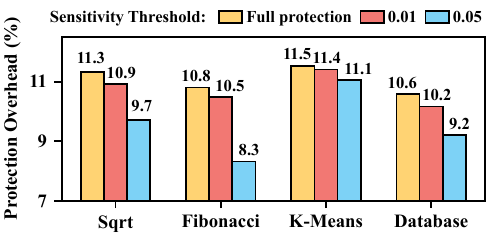}
    \caption{Comparison of protection overheads for (a) Sqrt, (b) Fibonacci, (c) K-Means , and (d) Data analysis in Homomorphic Database under different sensitivity thresholds.}
    \label{fig:application_sentivity}
\end{figure}

We perform a comprehensive overhead analysis of ResiliTFHE from three distinct perspectives: the application level, the ciphertext level, and the operator level.
\paragraph{\textbf{End-to-end applications}}
As illustrated in Fig.~\ref{fig:application_sentivity}, activating operator-level protection for all gate nodes within the homomorphic circuit incurs a protection overhead ranging from 10.6\% to 11.5\% relative to the unprotected baseline. By applying our sensitivity-aware, application-level deployment mechanism, this overhead can be further reduced. Specifically, adopting sensitivity thresholds of 0.01 and 0.05 lowers the average protection cost from 11.1\% to 10.8\% and 9.6\%, respectively, demonstrating the promising utility of this mechanism. Nevertheless, since the actual performance gains depend on both the user-specified threshold and the structural and topological characteristics of the target ciphertext circuit, we offer this method strictly as an optional configuration.

\begin{figure}[htbp]
    \centering
    \includegraphics[width=\linewidth]{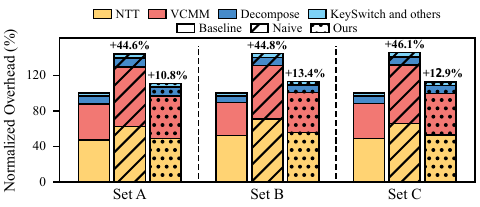}
    \caption{Operator breakdown and protection overhead under different parameter sets and schemes.}
    \label{fig:execution_overhead}
\end{figure}
\paragraph{\textbf{Ciphertext Evaluation}}
The runtime breakdown for a complete ciphertext evaluation (including PBS and KeySwitch) is detailed in Fig.~\ref{fig:execution_overhead}, together with the performance overhead caused by ABFT protection. 
Measured against the unprotected baseline, applying ABFT naively generates an overhead margin between 44.6\% and 46.1\%. This magnitude of performance degradation is unsustainable, as it further bottlenecks TFHE workloads. 
In contrast, ResiliTFHE reduces this additional cost to a range of 10.8\% to 13.4\%. 
Consequently, our design achieves average protection overhead reductions of 3.65$\times$ and 8.08$\times$ compared with the naive ABFT approach and DMR (nearly 100\% overhead), respectively.

\begin{figure*}[t]
    \centering
    \includegraphics[width=\linewidth]{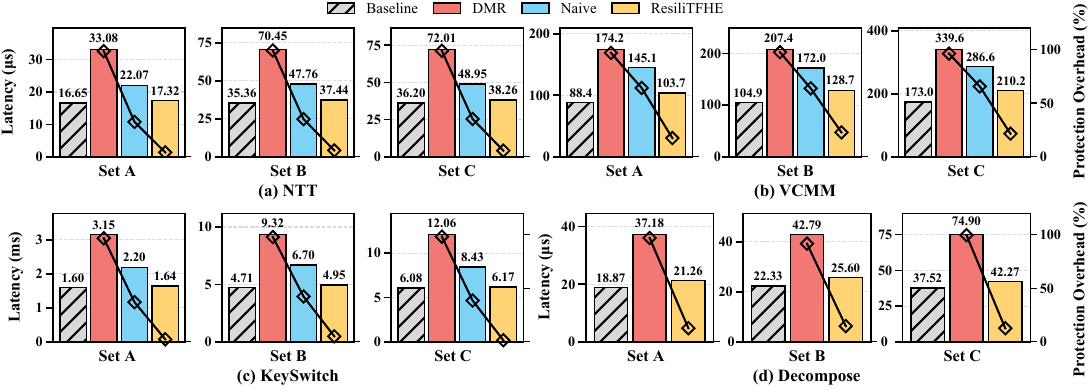}
    \caption{Latency and protection overhead comparison across different schemes and parameter sets: (a) NTT, (b) VCMM, (c) KeySwitch and (d) Decompose.}
    \label{fig:operator_overhead}
\end{figure*}

\paragraph{\textbf{Operators}}
Fig.~\ref{fig:operator_overhead} further details the execution latency and protection overhead for the performance-critical operators across four schemes: unprotected Baseline, DMR, Naive ABFT, and ResiliTFHE. First, the protection overhead for DMR remains stable at nearly 100\%. ResiliTFHE demonstrates substantial speedups in error detection. 
Specifically, compared with the Naive ABFT implementation, ResiliTFHE achieves average protection overhead reductions of 6.59$\times$, 3.15$\times$, and 13.05$\times$ for NTT, VCMM, and KeySwitch, respectively, across the three parameter sets. Compared with DMR, ResiliTFHE further achieves average protection overhead reductions of 19.03$\times$, 4.73$\times$, 32.3$\times$, and 7.21$\times$ for NTT, VCMM, KeySwitch, and Decompose, respectively.

\begin{figure*}[t]
    \centering
    \includegraphics[width=\linewidth]{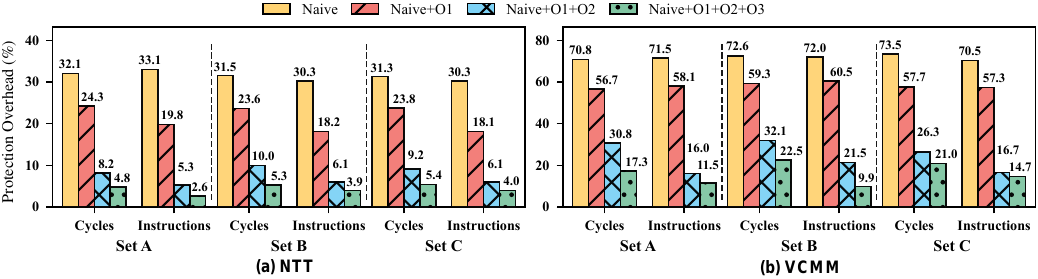}
    \caption{Ablation study of optimizations on (a) NTT and (b) VCMM: Overhead comparison in cycles and instructions across three parameter sets.}
    \label{fig:ablation_study}
\end{figure*}

\textbf{Ablation Study:} Fig.~\ref{fig:ablation_study} presents an incremental ablation study of the three optimization methodologies derived from our observations. Specifically, O1 denotes offline checksum coefficients pre-design, precomputation, and layout matching, O2 denotes segmented lazy reduction, and O3 denotes operator fusion. We evaluate four schemes: the naive ABFT, Naive+O1, Naive+O1+O2, and Naive+O1+O2+O3. 

The results show that the proposed optimizations consistently reduce the protection overhead for both NTT and VCMM across all parameter sets. 
In terms of CPU cycles, the average protection overhead decreases from 31.6\% to 5.2\% for NTT and from 72.3\% to 20.3\% for VCMM after applying all optimizations; the instruction-count overhead shows the same trend, dropping from 31.2\% to 3.5\% for NTT and from 71.3\% to 12.0\% for VCMM. 
Among the three optimization steps, O2 provides the largest marginal reduction in CPU-cycle overhead, reducing the average overhead by 14.8 percentage points for NTT and 28.2 percentage points for VCMM when added on top of O1. This indicates that segmented lazy reduction is the dominant contributor to overhead reduction, which is consistent with our observation that ABFT checksum computation is compute-bound and modular-arithmetic-heavy. A similar trend is also observed in instruction counts. O1 also provides a clear improvement by eliminating online checksum coefficient generation and avoiding layout rearrangement, while O3 further reduces the remaining overhead by fusing checksum computation into the protected operator and avoiding extra data traversals. Overall, the ablation results confirm that the three optimizations are complementary: O1 removes avoidable checksum-preparation and layout overhead, O2 reduces the arithmetic cost of checksum computation, and O3 improves data locality.

\section{Related Work}
Many prior studies have focused on improving the performance of TFHE, such as Strix~\cite{strix}, FPT~\cite{FPT} and Peregrine~\cite{Peregrine}, while the reliable execution of TFHE remains less explored. Correctness assurance for TFHE computation is instead often pursued through ZKP-based verifiable FHE~\cite{vfhehistory}; yet proof generation is expensive, with recent work reporting about 18 minutes to prove a single TFHE PBS on an Hpc7a.96xlarge platform~\cite{VFHE}. Moreover, ZKP-based approaches mainly aim to verify the correctness of the FHE computation result, rather than protecting the TFHE execution process, which is the focus of this work.

Recent studies have begun to explore reliability issues in FHE systems, but they mainly focus on arithmetic FHE schemes such as CKKS/BFV rather than TFHE. GlitchFHE~\cite{glitchfhe} studies the fault effects of arithmetic FHE and demonstrates fault-injection attacks on CKKS and BFV. Chen et al.~\cite{chen2026reliable} propose a reliable CKKS framework for web services that focuses on transmission and memory faults, targeting service-level robustness for CKKS. In addition, ReliaFHE~\cite{reliafhe} proposes a reliable FHE accelerator design, which protects important operators in CKKS/BFV-style schemes. In summary, existing FHE reliability studies have not yet adequately covered TFHE. This work addresses this gap by analyzing fault effects in TFHE and proposing a resilient framework for TFHE evaluation on CPUs.

\section{Conclusion}
This paper presented ResiliTFHE, a resilient framework for TFHE evaluation on CPUs. Through fault-injection experiments, we showed that even an SBF fault in TFHE can cause stealthy silent data corruptions with plausible yet incorrect decrypted outputs. Guided by these observations, ResiliTFHE protects performance-critical TFHE operators using optimized ABFT error detection and algebraic reconstruction, and further supports sensitivity-aware deployment to balance reliability and overhead. 
Experimental results demonstrate that ResiliTFHE maintains near fault-free accuracy under increasing fault rates while limiting full-protection end-to-end overhead to 10.6\%--11.5\% and achieving an 8.08$\times$ average reduction in protection overhead compared with DMR.

\section{Acknowledgment}
The authors used ChatGPT (OpenAI) solely for English language editing and grammar polishing to improve the readability and clarity of the manuscript. The authors reviewed and verified all AI-assisted edits. The tool was not used to generate scientific ideas, technical content, experimental results, figures, code, or conclusions.
\bibliographystyle{IEEEtran}
\bibliography{references}
\end{document}